\documentclass[
  reprint,
  aps,
  pra,
  superscriptaddress,
  amsmath,
  amssymb,
  floatfix
]{revtex4-2}

\usepackage{graphicx}
\usepackage{dcolumn}
\usepackage{bm}
\usepackage{braket}
\usepackage[colorlinks=true,
            linkcolor=blue,
            citecolor=blue,
            urlcolor=blue]{hyperref}

\begin{document}


\title{Quantum Key Distribution with Time-Bin Entangled Photon Pairs from Quantum Dots}

\author{Urmimala Dewan}
\email{d.urmimala@iitg.ac.in}
\affiliation{Department of Physics,
Indian Institute of Technology Guwahati,
Guwahati 781039, Assam, India}

\author{Parvendra Kumar}
\email{parvendra@iitd.ac.in}
\affiliation{Optics  and  Photonics Centre, Indian Institute of Technology Delhi, Hauz Khas, New Delhi-110016, India}

\author{Amarendra K. Sarma}
\affiliation{Department of Physics,
Indian Institute of Technology Guwahati,
Guwahati 781039, Assam, India}

\begin{abstract}
Entangled photons constitute the key resources for various applications in quantum communication, quantum sensing, and quantum computing. Here, we theoretically investigate the generation of time-bin entangled photon pairs from a self-assembled quantum dot. The unavoidable coupling between the excitons and the phonon bath is incorporated using polaron theory, and the impact of phonon-bath temperature on the degree of time-bin entanglement is analyzed through concurrence. Then, we investigated the BBM92 quantum key distribution (QKD) parameters, such as qubit error rate and secure key rate, with respect to propagation distance in optical fibers and phonon-bath temperature. The QKD parameters obtained with the QD entangled photon source are also compared with those of a specific optimized source of entangled photons based on spontaneous parametric down-conversion in a nonlinear crystal. We show how the degree of entanglement reduces at increased temperatures due to the partial loss of coherence between early and late time-bin photons. Subsequently, we demonstrate how this phenomenon translates into the reduction of the secure key rate by computing the qubit error rate through the visibility of two-photon interference. Our results indicate that the time-bin entangled photons based on the quantum dot source perform slightly better than the SPDC-based photons only at low temperatures.
\end{abstract}

\maketitle


\section{Introduction}
\label{sec:intro}
Quantum states of light, including single-photon states, squeezed states, and entangled photons, play a crucial role in the practical implementation of various protocols in quantum key distribution, quantum sensing, and quantum computing ~\cite{Zhang2025, Minati2026, Wang2025}. Various distinct physical platforms have been utilized for generating entangled photon pairs. These platforms include quantum emitters based on both atomic and solid-state systems, such as quantum dots (QDs) and quantum defects, as well as processes like spontaneous parametric down-conversion (SPDC) and four-wave mixing in nonlinear media. The entangled photon pairs can be produced in different degrees of freedom, encompassing polarization, frequency, spatial dimensions, and time- and frequency-bins \cite{Park2019, Wang2020, Kaur2025}. QD-based sources are among the key platforms for generating quantum light, including entangled photons. This is largely due to their ability to produce light on demand and their compatibility with photonic integration devices \cite{Pan2026, Chanana2022, Hohn2026}.

Recently, several studies—both theoretical and experimental—have focused on the generation of time-bin entangled photon pairs from quantum dots \cite{Jayakumar2014, Gines2021, Bracht2024} and their applications in quantum key distribution \cite{Schimpf2021, Yu2025, Wang2026}. Time-bin, or energy-time, entanglement is particularly appealing compared to polarization-entangled photons because it mitigates propagation effects in optical fiber, such as polarization mode dispersion and polarization-dependent losses \cite{Xavier2025,Singh2026,Kim2024}. However, the existing research on time-bin entanglement typically examines the relevant exciton and biexciton states of quantum dots for theoretical modeling without explicitly addressing the unavoidable exciton-phonon coupling. Its role in time-bin entanglement remains unclear in experimental studies \cite{Huber2016, Aumann2022}. Additionally, it is unclear how time-bin entanglement performs in quantum key distribution when exciton-phonon coupling is present \cite{Lehner2023, Snow2026, Dewan2026}.

In this work, we develop a master equation based on the polaron transformation to account for exciton–phonon coupling in a self-assembled quantum dot (QD) and investigate its influence on the generation of time-bin entangled photon pairs. We quantify the degree of time-bin entanglement using concurrence and examine its dependence on the phonon-bath temperature. We further investigate how phonon-induced loss of coherence between the early and late time bins affects the performance of the BBM92 quantum key distribution (QKD) protocol. To this end, we determine the quantum bit error rate (QBER) from the visibility of two-photon interference and evaluate the secure key rate as a function of fiber length and phonon-bath temperature. Finally, we compare the QKD performance of the QD-based photon source with that of an optimized source based on spontaneous parametric down-conversion (SPDC) to identify the temperature regime in which the QD-based source offers a performance advantage.


\section{Generation of Time-Bin Entangled Photons}
\label{sec:generation}
\begin{figure*}
    \includegraphics[width=1.9\columnwidth]{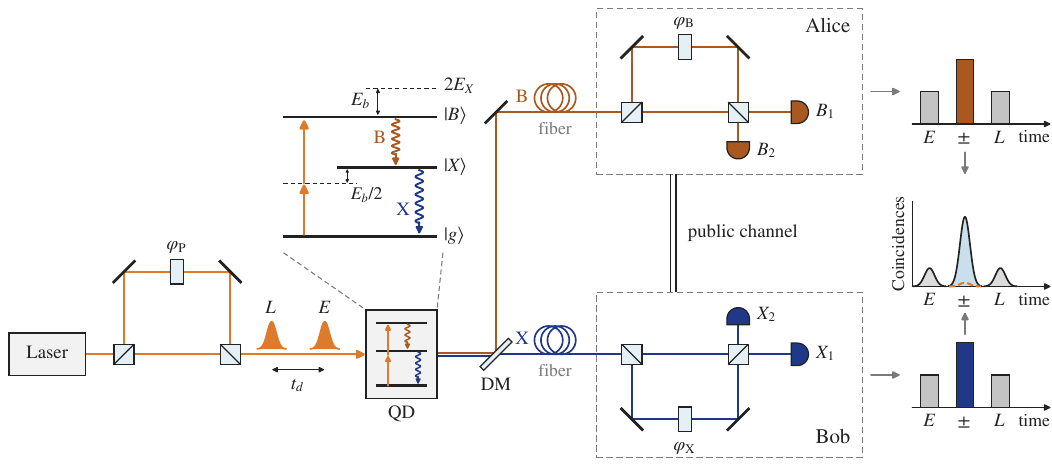}
    \caption{Time-bin entanglement generation and BBM92 measurement setup. An unbalanced Mach–Zehnder interferometer (UMZI) splits each pump pulse into two excitation pulses separated by a delay $t_d$, which drive the QD transition $\ket{g}\rightarrow\ket{B}$ via two-photon excitation. The resulting biexciton–exciton cascade, $\ket{B}\rightarrow\ket{X}\rightarrow\ket{g}$, generates a photon pair, with the biexciton (B) and exciton (X) photons sent to Alice and Bob, respectively. Each photon is analyzed using a UMZI with the same delay $t_d$. The side peaks in the coincidence histogram correspond to the early ($\ket{E}$) and late ($\ket{L}$) time bins, while the middle peak results from the indistinguishable early–late and late–early detection alternatives and enables projection onto superposition states of the two time bins.}
    \label{fig:setup}
\end{figure*}
In this section, we investigate the generation of time-bin-entangled photons from a quantum dot (QD).
Time-bin encoding uses the temporal degree of freedom of photons, with the time axis divided into well-separated intervals, or time bins.
We consider two time bins, denoted by early (\(E\)) and late (\(L\)), separated by a time interval \(t_d\). 
To generate the two excitations, a short pump pulse is sent through an unbalanced Mach–Zehnder interferometer (UMZI), producing the two phase-coherent copies.
These pulses, referred to as the early and late pulses, drive the quantum emitter with sufficiently low excitation probabilities, ensuring that the emitter can be excited by either pulse and establishing a coherent superposition of early and late excitation events.
The corresponding states, \(\{|E\rangle,|L\rangle\}\), form an orthonormal basis for the time-bin degree of freedom. 
A coherent superposition of these states is given by \(\frac{1}{\sqrt{2}}
\left(|E\rangle+e^{i\phi_{p}}|L\rangle\right),
\) where \(\phi_p\) is the relative phase between the two temporal modes.

We consider a self-assembled QD with a biexciton-exciton radiative cascade, as schematically illustrated in Fig. 1.
The QD is modelled as a three-level system comprising the ground state \(|g\rangle\), exciton state \(|X\rangle\), and biexciton state \(|B\rangle\), with energies \(E_g=0\), \(E_X=\hbar\omega_X\), and \(E_B=\hbar\omega_B\), respectively. 
The biexciton is prepared through resonant two-photon excitation (TPE), in which two pump photons jointly drive the ground-to-biexciton transition.
The resonance condition is \(2\omega_L=\omega_B\),
where \(\omega_L\) is the pump-laser frequency. 
This selective excitation suppresses unwanted incoherent excitation and reduces re-excitation during the radiative cascade.
The biexciton subsequently decays through the transitions \(|B\rangle\rightarrow|X\rangle\) and \(|X\rangle\rightarrow|g\rangle\), emitting a pair of photons. 
Let \(\tau_B\) and \(\tau_X\) denote the corresponding radiative lifetimes.
We consider the regime \(\tau_B,\tau_X\ll t_d\),
in which the QD has decayed back to its ground state \(\vert g\rangle\) before the arrival of the late pump pulse. 
The two excitation events, therefore, can be treated as temporally separated and independently. 
The resulting two-photon state is consequently a coherent superposition of the early-early and late-late emission:
\begin{equation}
  |\Psi\rangle=\frac{1}{\sqrt{2}}
\left(
|E\rangle_B|E\rangle_X+
e^{i\phi_{p}}|L\rangle_B|L\rangle_X
\right)
\label{Eq:entangled state}
\end{equation}

where \(|E\rangle\) and \(|L\rangle\) denote the early and late temporal modes, respectively, and the subscripts \(B\) and \(X\) label the biexciton and exciton photons, \(\phi_p\) being the phase of the pump interferrometer carried onto the entangled state.
These photons are distinguishable by their emission energies, separated by the biexciton binding energy $E_{\rm bind}$.
For the analysis of the generated state, the biexciton and exciton photons are passed through separate frequency-resolved  unbalanced interferometers, each with an arm-length difference corresponding to $t_d$
The time-bin coherence is accessed through post-selection of two-photon coincidence events in which the alternative interferometer paths are indistinguishable.

In the rotating-wave approximation (RWA), the QD Hamiltonian is given by,
\begin{equation}
H_{\mathrm{QD}}(t)=\hbar\Delta |X\rangle\langle X|
+\frac{\hbar\Omega(t)}{2}
\left(|g\rangle\langle X|+|X\rangle\langle B|+\mathrm{H.c.}\right),
\label{eq:H}
\end{equation}
where \(\Delta=\omega_X-\omega_L\) is the exciton detuning from the laser frequency, and \(\Omega(t)\) denotes the time-dependent excitation amplitude. The Gaussian pulse envelope is expressed as
\(\Omega(t)=\Omega_0\exp\left[-\frac{(t-t_0)^2}{t_p^2}\right],
\)
where \(\Omega_0\), \(t_0\), and \(t_p\) are the pulse amplitude, temporal centre, and pulse-width parameter, respectively.
Following biexciton preparation, the QD undergoes a radiative cascade, emitting biexciton and exciton photons into the corresponding time bin. The resulting two-photon state is Eq. \eqref{Eq:entangled state}.
The two-photon state is characterized through quantum state tomography (QST), which reconstructs its density matrix $\rho^{\mathrm{TP}}$ from coincidence measurements.
In the time-bin basis,
\begin{equation}
\rho^{\mathrm{TP}} =
\begin{pmatrix}
\alpha_{EE} &0 & 0 & \gamma \\
0 & \beta_{EL} & 0 & 0 \\
0 & 0 & \beta_{LE} & 0 \\
\gamma^{*} & 0 & 0 & \alpha_{LL}
\end{pmatrix}
\label{eq:rhoTPmatrix}
\end{equation}
Here $\alpha_{EE}$ ($\alpha_{LL}$) is the probability that both photons fall in the early (late) bin, $\beta_{EL}$ ($\beta_{LE}$) is the probability that the biexciton photon is early (late) and the exciton photon late (early), and $\gamma$ is the coherence between $|EE\rangle$ and $|LL\rangle$.

The tomography is based on post-selected projective measurements of the photons emitted by the QD~\cite{Aumann2022}. As illustrated in Fig.~\ref{fig:setup}, the biexciton and exciton photons are sent into separate analyzing UMZIs, each with a path-length difference corresponding to the time-bin separation $t_d$. Photon detectors record the coincidence counts for different projections of the two photons. To extract the single events and the coincidences between the outputs of the two interferometers, the arrival times are recorded relative to the pump pulse. In coincidence detection, a pair emitted early that takes both long arms cannot be distinguished from a pair emitted late that takes both short arms. The two-photon amplitudes interfere, which gives access to the coherence between $|E\rangle_B|E\rangle_X$ and $|L\rangle_B|L\rangle_X$. By varying the interferometer phases and recording the resulting coincidences, we obtain the populations and coherences of the time-bin state.

To model the coincidence statistics, we calculate multi-time photon correlation functions that include radiative decay and exciton--phonon interactions. Phonon-induced decoherence affects the temporal coherence of the emitted photons and hence the entanglement of the two-photon state in quantum dots. We therefore first develop a polaron master equation (PME) for the three-level QD, which includes the exciton--phonon coupling. Its dynamics provide the multi-time correlation functions needed for the coincidence probabilities and for the reconstruction of $\rho^{\mathrm{TP}}$, whose elements are
\begin{equation}
\rho^{\mathrm{TP}}_{ij,kl}=\frac{G^{(2)}_{ij,kl}}{\mathrm{Tr}\{G^{(2)}\}},
\label{eq:rhoelements}
\end{equation}
with
\begin{align}
G^{(2)}_{ij,kl}=\int_0^{T_w}\!dt_1\int_0^{T_w}\!dt_2\,
\Big\langle \mathcal{T}_-\!\left[a^{\dagger}_{k,B}(t_1)\,a^{\dagger}_{l,X}(t_2)\right]\notag\\
\mathcal{T}_+\!\left[a_{j,X}(t_2)\,a_{i,B}(t_1)\right]\Big\rangle,
\label{eq:G2}
\end{align}
and $i,j,k,l\in\{E,L\}$.
For $t_d\gg\tau_B,\tau_X$, the QD relaxes to $\ket{g}$ before the late pulse arrives, and the two-time correlations in Eq.~\eqref{eq:G2} reduce to integrals
over a single time, as discussed in Appendix~\ref{app:B}.
\subsection{Polaron Master Equation}
\label{sec:polaron}
To include the exciton-phonon interaction, we couple every level of the QD cascade to a bath of longitudinal-acoustic (LA) phonons, modeled as harmonic oscillators with wave vector $\mathbf{q}$, frequency $\omega_{\mathbf{q}}$ and annihilation (creation) operator $b_{\mathbf{q}}$ ($b_{\mathbf{q}}^{\dagger}$). The bath and its coupling to the dot are
\begin{align}
H_B&=\hbar\sum_{\mathbf{q}}\omega_{\mathbf{q}}\,b_{\mathbf{q}}^{\dagger}b_{\mathbf{q}},\label{eq:HB}\\
H_{\text{e-ph}}&=\hbar\left(|X\rangle\langle X|+2|B\rangle\langle B|\right)\sum_{\mathbf{q}}\lambda_{\mathbf{q}}\left(b_{\mathbf{q}}+b_{\mathbf{q}}^{\dagger}\right).
\label{eq:Heph}
\end{align}
The factor of 2 in front of $|B\rangle\langle B|$ reflects that the biexciton contains two excitons, so it couples to the lattice with twice the exciton strength~\cite{Manson2016}. The coupling enters only through the spectral density
\begin{equation}
J(\omega)=\sum_{\mathbf{q}}\lambda_{\mathbf{q}}^{2}\,\delta(\omega-\omega_{\mathbf{q}})=\alpha_p\,\omega^{3}e^{-\omega^{2}/2\omega_b^{2}},
\label{eq:J}
\end{equation}
with coupling strength $\alpha_p$ and cutoff frequency $\omega_b$.
The exciton-phonon coupling is described microscopically through the dominant deformation-potential interaction.

To treat the exciton-phonon coupling nonperturbatively, we apply the polaron transformation $H'=e^{P}H_{\rm tot}e^{-P}$, where $H_{\rm tot}=H_{\rm QD}+H_B+H_{\text{e-ph}}$ and
\begin{equation}
P=\left(|X\rangle\langle X|+2|B\rangle\langle B|\right)\sum_{\mathbf{q}}\frac{\lambda_{\mathbf{q}}}{\omega_{\mathbf{q}}}\left(b_{\mathbf{q}}^{\dagger}-b_{\mathbf{q}}\right).
\label{eq:P}
\end{equation}
It removes $H_{\text{e-ph}}$ exactly and lowers the exciton and biexciton energies by $\hbar\Delta_P$ and $4\hbar\Delta_P$, respectively, with $\Delta_P=\int_0^{\infty}d\omega\,J(\omega)/\omega$. We absorb these polaron shifts into $\omega_X$ and $E_B$. The optical transitions pick up the displacement operators $B_\pm=\exp\!\left[\pm\sum_{\mathbf{q}}(\lambda_{\mathbf{q}}/\omega_{\mathbf{q}})(b_{\mathbf{q}}^{\dagger}-b_{\mathbf{q}})\right]$, which are the same for both transitions because each changes the exciton number by one. Writing $B_\pm=\langle B\rangle+\delta B_\pm$, we obtain $H'=H'_S(t)+H_B+H'_I(t)$, with the system Hamiltonian
\(
H'_S(t)=\hbar\Delta\,|X\rangle\langle X|+\langle B\rangle X_g(t)
\)
and the system-bath interaction
\begin{equation}
H'_I(t)=X_g(t)\,\zeta_g+X_u(t)\,\zeta_u .
\label{eq:HI}
\end{equation}
The system operators are
\begin{align}
X_g(t)=\frac{\hbar}{2}\left[\Omega(t)\sigma_++\Omega^{*}(t)\sigma_-\right],\notag\\
X_u(t)=\frac{i\hbar}{2}\left[\Omega^{*}(t)\sigma_{-}-\Omega(t)\sigma_{+}\right],
\label{eq:XgXu}
\end{align}
with $\sigma_-=\sigma_+^{\dagger}=|g\rangle\langle X|+|X\rangle\langle B|$, and the bath operators are $\zeta_g=(\delta B_++\delta B_-)/2$ and $\zeta_u=(\delta B_{-}-\delta B_{+})/2i$. Phonons therefore renormalize the Rabi frequency to $\langle B\rangle\Omega(t)$, where
\begin{equation}
\langle B\rangle=\exp\!\left[-\frac12\int_0^{\infty}d\omega\,\frac{J(\omega)}{\omega^{2}}\coth\!\left(\frac{\hbar\omega}{2k_BT}\right)\right]
\label{eq:FC}
\end{equation}
is the Franck-Condon factor at bath temperature $T$.

Treating $H'_I$ to second order in the Born-Markov approximation yields the polaron master equation
\begin{equation}
\frac{d\rho}{dt}=-\frac{i}{\hbar}\left[H'_S(t),\rho\right]+\mathcal L_{\rm rad}\rho+\mathcal L_{\rm ph}(t)\rho,
\label{Eq:PME}
\end{equation}
\begin{figure*}
    \centering
    \includegraphics[width=2.0\columnwidth]{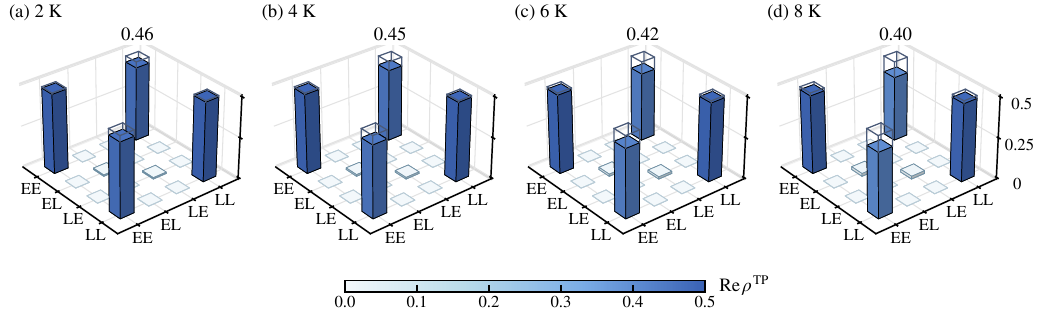}
    \caption{The histograms of the reconstructed two-photon density matrix $\rho^{\mathrm{TP}}$ for various temperatures, $T=2$, 4, 6, and 8~K. The diagonal elements show the population, and the anti-diagonal elements represent the coherences.}
    \label{fig:rhoTP}
\end{figure*}
where $\rho$ is the reduced density operator of the QD.
, $\mathcal L_{\rm rad}$ describes the radiative decay of the biexciton and exciton, and $\mathcal L_{\rm ph}(t)$ is the phonon dissipator. We treat the QD as the system and the phonons as a thermal bath. The exciton-phonon coupling is described microscopically through the dominant deformation-potential interaction, while the coupling of the dot to the photon continuum enters phenomenologically, assuming weak coupling to the photonic bath~\cite{Dewan2026}. The radiative term is
\begin{equation}
\mathcal L_{\rm rad}=\frac{\gamma_B}{2}\,\mathcal L(|X\rangle\langle B|)+\frac{\gamma_X}{2}\,\mathcal L(|g\rangle\langle X|),
\label{eq:Lrad}
\end{equation}
with $\mathcal L(O)\rho=2O\rho O^{\dagger}-O^{\dagger}O\rho-\rho O^{\dagger}O$, where $\gamma_B$ and $\gamma_X$ are the radiative decay rates of the biexciton and exciton. The phonon dissipator is
\begin{align}
\mathcal L_{\rm ph}(t)\rho=-\frac{1}{\hbar^{2}}\int_0^{\infty}\!d\tau\sum_{m=g,u} \notag \\
\Big\{G_m(\tau)\big[X_m(t),X_m(t,\tau)\rho(t)\big]+{\rm H.c.}\Big\},
\label{eq:Lph_main}
\end{align}
with $X_m(t,\tau)=e^{-iH'_S(t)\tau/\hbar}X_m(t)\,e^{iH'_S(t)\tau/\hbar}$. The polaron Green's functions are $G_g(\tau)=\langle B\rangle^{2}\{\cosh[\varphi(\tau)]-1\}$ and $G_u(\tau)=\langle B\rangle^{2}\sinh[\varphi(\tau)]$, and
\begin{equation}
\varphi(\tau)=\int_0^{\infty}d\omega\,\frac{J(\omega)}{\omega^{2}}\left[\coth\!\left(\frac{\hbar\omega}{2k_BT}\right)\cos\omega\tau-i\sin\omega\tau\right]
\label{eq:phi}
\end{equation}
is the phonon correlation function at bath temperature $T$.
\begin{table}[t]
\caption{Parameters used in the numerical calculations considering  InGaAs/GaAs quantum dot. The phonon spectral
density is $J(\omega)=\alpha_p\,\omega^3\exp(-\omega^2/2\omega_b^2)$ and the
pulse envelope is $\Omega(t)\propto\exp[-(t-t_0)^2/t_p^2]$ \cite{Kim2022, Manson2016}.}
\label{tab:params}
\label{tab:parameters}
\begin{ruledtabular}
\begin{tabular}{lll}
Parameter & Symbol & Value \\
\hline
Phonon coupling strength & $\alpha_p$ & $0.03~\mathrm{ps}^2$ \\
Phonon cutoff energy & $\hbar\omega_b$ & $1~\mathrm{meV}$ \\
Excitation pulse width & $t_p$ & $6~\mathrm{ps}$ \\
Pulse offset & $t_0$ & $10~\mathrm{ps}$ \\
Early-late separation & $t_d$ & $3~\mathrm{ns}$ \\
\hline
Fiber attenuation & $\alpha$ & $0.20~\mathrm{dB/km}$ \\
Efficiency without fiber & $\eta_A,\ \eta_B$ & $1.39\%,\ 1.39\%$ \\
Dark counts per gate & $d_A=d_B$ & $6\times10^{-6}$ \\
Basis-reconciliation factor & $q$ & $1/2$ \\
Mean pair number (SPDC) & $\mu$ & $0.049$ \\
Initial visibility of SPDC & $V^{\rm SPDC}_{0}$ &$0.94$ \\
\end{tabular}
\end{ruledtabular}
\end{table}
To evaluate the commutator in $\mathcal L_{\rm ph}$, we freeze the pulse at its value at time $t$ during the phonon memory time, so that $H'_S(t)$ is constant inside $X_m(t,\tau)$. The three-level $H'_S(t)$ can then be diagonalized analytically, and $X_m(t,\tau)$ follows in closed form (Appendix~\ref{app:polaron}).

\subsection{Quantum State Tomography}
\label{sec:tomography}

We reconstruct the two-photon density matrix \(\rho^{\rm TP}\) from the dot density matrix \(\rho\) using projective quantum state tomography. The emitted electric field is passed through analysis interferometers, and the corresponding detector counts are simulated following the procedure described in Refs.~\cite{james2001,Takesue2009}.
Behind each analyzing UMZI, photon detections are resolved into three time
windows separated by $t_d$ [Fig.~2(b)]. The first and third windows project
onto $\ket{E}$ and $\ket{L}$. In the middle window, early photons from the long
arm and late photons from the short arm follow indistinguishable paths, so
detection projects onto $(\ket{E}+e^{i\phi_j}\ket{L})/\sqrt{2}$, where
$\phi_j$ is the analyzer phase~\cite{Jayakumar2014,Takesue2009}.
Setting $\phi_j=0$ and $-\pi/2$ yields
\begin{equation}
\ket{+}=\frac{\ket{E}+\ket{L}}{\sqrt{2}},\qquad
\ket{R}=\frac{\ket{E}-i\ket{L}}{\sqrt{2}} .
\label{eq:plusR}
\end{equation}
Combining the four single-photon projections
$\{\ket{E},\ket{L},\ket{+},\ket{R}\}$ for the B and X photons gives  16 joint projective measurements, with each photon projected onto one of the four states \(\{\ket{E},\ket{L},\ket{+},\ket{R}\}\).
The measurement states are written as \(\ket{\psi_\nu}=\ket{\phi_{1\nu}}\ket{\phi_{2\nu}}\), where \(\ket{\phi_{1\nu}}\) and \(\ket{\phi_{2\nu}}\) denote the projection states of the biexciton and exciton photons, respectively. 
The resulting coincidence counts \(n_\nu\) are given by
\begin{equation}
n_\nu=c\,\bra{\psi_\nu}\rho^{\rm TP}\ket{\psi_\nu},
\qquad \nu=1,\ldots,16,
\label{eq:counts}
\end{equation}
where \(c\) is an overall detection-efficiency factor determined by the experimental configuration (Appendix). 
The two-photon density matrix is then obtained through the linear reconstruction procedure of Ref.~\cite{james2001, Aumann2022}:
\begin{equation}
\rho^{\rm TP}=\frac{1}{c}\sum_{\nu=1}^{16}M_{\nu}n_{\nu},
\qquad
c=\sum_{\nu=1}^{16}\mathrm{Tr}(M_\nu)n_\nu,
\label{Eq:rho_TP}
\end{equation}
where the matrices \(M_\nu\) are determined solely by the chosen set of projection states.
The reconstructed $\rho^{\rm TP}$, in the basis
$\{\ket{EE},\ket{EL},\ket{LE},\ket{LL}\}$ from Eq. \eqref{eq:counts} and \eqref{Eq:rho_TP} is shown in Fig \ref{fig:rhoTP}, which is used to quantify the photon-pair entanglement and to evaluate the source-limited Visibility.

Figure~\ref{fig:rhoTP} shows histograms of the reconstructed two-photon density matrix $\rho^{\mathrm{TP}}$ at temperatures $T=2$, $4$, $6$, and $8~\mathrm{K}$. The diagonal elements $\rho^{\mathrm{TP}}_{EE,EE}$ and $\rho^{\mathrm{TP}}_{LL,LL}$ correspond to the populations of the early-early and late-late time-bin components, respectively, while the off-diagonal elements represent the coherences between different two-photon basis states.

\begin{figure}[h!]
    \centering
    \includegraphics[width=.9\columnwidth]{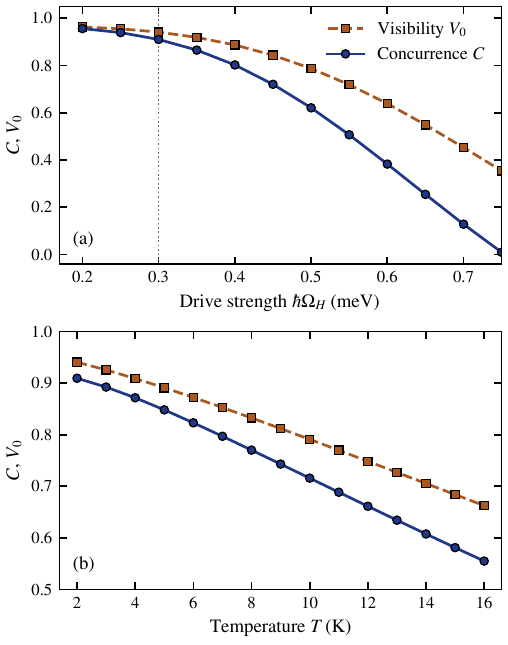}
    \caption{Concurrence $C$ and source visibility $V_0$ as functions of (a) the drive strength $\hbar\Omega_0$ at $T=2$~K and (b) the phonon-bath temperature $T$ at $\hbar\Omega_0=0.3$~meV.}
    \label{fig:Concurrence}
\end{figure}

Ideally, the populations of the cross-time-bin states, $\rho^{\mathrm{TP}}_{EL,EL}$ and $\rho^{\mathrm{TP}}_{LE,LE}$, vanish.
However, these elements become increasingly pronounced as temperature rises, indicating a growing contribution from undesired mixed time-bin components.
In addition, the coherence between the early-early and late-late components decreases with increasing temperature, reflecting the loss of phase coherence induced by exciton-phonon interactions~\cite{Huber2016}. 
This degradation of coherence directly affects the entanglement of the emitted photon pairs, as reflected in the temperature dependence of the concurrence shown in Fig.~\ref{fig:Concurrence}(b).
\section{Time-bin encoded photon based Quantum Key Distribution}

In the BBM92 protocol, Alice and Bob each receive one photon of an entangled pair and measure it independently in one of two randomly chosen bases. 
They then compare their basis choices over an authenticated
classical channel and keep only the coincidences measured in the same basis, which form the sifted key. Ideally, these outcomes are perfectly correlated.
Imperfections in state preparation, transmission, and
detection introduce errors, which are quantified by the quantum bit error rate (QBER).
The QBER quantifies the fraction of mismatched bits in the sifted key shared between Alice and Bob and provides a measure of the errors introduced during quantum transmission and measurement.
Since such imperfections can compromise the correlations
shared by Alice and Bob, their contribution is conservatively accounted for as potential
information leakage to an eavesdropper, Eve.
Error correction and privacy amplification are finally applied to distil a secure key.

We first quantify the intrinsic errors arising solely from imperfect state preparation. 
The degree of entanglement of the photon pair is sensitive to the exciton-phonon interaction and to the drive strength~\cite{Jayakumar2014}.
Figure~\ref{fig:Concurrence} shows the concurrence $C$ and the visibility $V_0$ as functions of (a) the drive strength and (b) the temperature. 
The concurrence, which measures the degree of
entanglement, and can be obtained directly from the two-photon density matrix $\rho^{TP}$ by calculating the four eigenvalues $e_{j}$ of the matrix $M$ = $\rho^{TP}\mathcal{A}(\rho^{TP})^{*}\mathcal{A}$,  where $(\rho^{TP})^{*}$ represents the complex conjugated two-photon density matrix, and $\mathcal{A}$ is the anti-diagonal matrix with elements $(-1,   1,   1,-1)$. Then, concurrence $C$ is defined as, $C$ = $max(0,  \sqrt e_{1}-\sqrt e_{2}-\sqrt e_{3}-\sqrt e_{4})$, eigenvalues are sorted in decreasing order $e_{j+1}\leq e_{j}$.
The visibility describes the quality of the two-photon interference.
It compares the maximum and minimum coincidence counts, $N_{\max}$ and $N_{\min}$, experimentally, obtained when the analyzer phases are varied,
\begin{equation}
V=\frac{N_{\max}-N_{\min}}{N_{\max}+N_{\min}} .
\label{eq:visibility}
\end{equation}
Theoretically, the quality of the source for QKD is quantified through the quantum bit error rate, calculated directly from the reconstructed two-photon density matrix.
For time-bin encoding, the QBER can be evaluated from the correlations in the time-bin basis $\{\ket{E},\ket{L}\}$ or in the diagonal basis $\{\ket{+},\ket{-}\}$, and its value depends on this choice. 
For BBM92, we consider~\cite{Schimpf2021},
\begin{equation}
  E_0=\frac12\sum_{i=1}^{4}\langle O_i|\rho^{\mathrm{TP}}|O_i\rangle,
  \label{eq:E0}
\end{equation}
\begin{figure}
    \centering
    \includegraphics[width=.9\columnwidth]{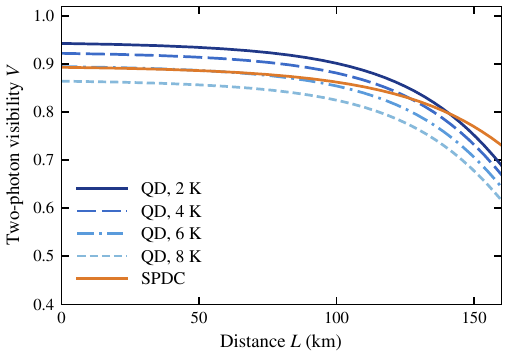}
    \caption{Two-photon visibility plots with (a) driving strength (b) with temperature at $\hbar\Omega_{0} = 0.3$ meV.}
    \label{fig:visibility}
\end{figure}
where the measurement states $|O_i\rangle\in\{|E\rangle_B|L\rangle_X,\,|L\rangle_B|E\rangle_X,\,|{+}\rangle_B|{-}\rangle_X,\,|{-}\rangle_B|{+}\rangle_X\}$, with $|\pm\rangle=(|E\rangle\pm|L\rangle)/\sqrt2$, correspond to the cross-correlated outcomes in the two orthogonal bases. 
This provides a measure of the intrinsic error associated with the generated state, independent of channel loss and detector imperfections
The QBER is then directly related to the visibility through, 
\begin{equation}
    E = (1-V)/2
    \label{eq:qber}
\end{equation}
\begin{figure}[h!]
    \centering
    \includegraphics[width=.9\columnwidth]{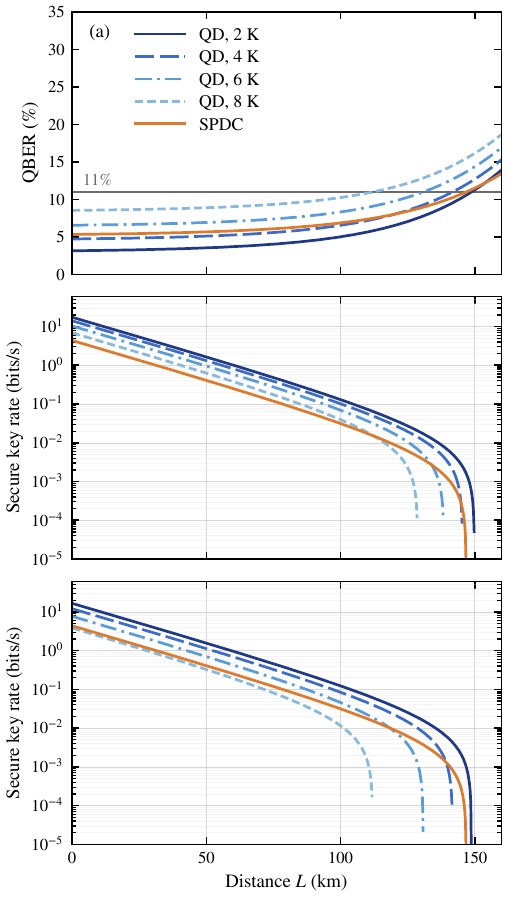}
    \caption{(a) QBER and (b) secure key rate as functions of the fibre length $L$ for the QD source at $T=2$, 4, 6, and 8~K ($\hbar\Omega_0=0.3$~meV) and the SPDC source ($\mu=0.049$). The horizontal line in (a) indicates the 11\% security threshold. The repetition rates are 80~MHz and 18.02~MHz for the QD and SPDC sources, respectively.}
    \label{fig:qkd}
\end{figure}

The key distribution performance is further affected by the channel
transmission, the detector dark counts, and imperfections in the analyzing
interferometers. Adapting the model of Ref.~\cite{Kim2022} to the QD source, we
write the two-photon interference visibility observed by Alice and Bob as
\begin{equation}
V_{\mathrm{QD}} =
\frac{
    \frac{1}{8}\langle n\rangle_{\mathrm{blink}}\eta_A\eta_B T_A T_B
}{
    \frac{1}{8}\langle n\rangle_{\mathrm{blink}}\eta_A\eta_B T_A T_B
    + 2A_{\mathrm{QD}}
}
V_0,
\label{eq:visibility_qd}
\end{equation}
where $V_0$ is the visibility of the source. 
The numerator is the contribution of true coincidences from the same photon pair, and the denominator also includes the accidental coincidences,
\begin{align}
A_{\mathrm{QD}} ={}&
\frac{1}{16}\eta_{\mathrm{blink}}g^{(2)}(0)
\langle n\rangle^2\eta_A\eta_B T_A T_B
+\frac{1}{4}\langle n\rangle_{\mathrm{blink}}\eta_A T_A d_B
\nonumber\\
&+\frac{1}{4}\langle n\rangle_{\mathrm{blink}}\eta_B T_B d_A
+d_A d_B .
\label{eq:A_QD}
\end{align}
The four terms in Eq.~(\ref{eq:A_QD}) describe photons from different pairs, a photon at Alice with a dark count at Bob, a photon at Bob with a dark count at Alice, and two dark counts, respectively.
Here $\langle n\rangle$ is the mean number of photon pairs per
pulse from the QD, given by the biexciton population, $\eta_{\rm blink}$ is the fraction of time in which the QD is optically active, and $\langle n\rangle_{\rm blink}=\eta_{\rm blink}\langle n\rangle$. 

The second-order correlation 
\begin{equation}
g^{(2)}(0) = \frac{{\int^{T_w}_{0}dt\int^{T_w}_{0}d\tau \langle a^{\dagger}(t)a(t+
\tau) a^{\dagger}(t+\tau)a(t)\rangle}}{\int^{T_w}_{0}dt\int^{T_w}_{0}d\tau \langle a^{\dagger}(t)a(t)\rangle \langle a^{\dagger}(t+\tau)a(t+\tau)\rangle}.
\label{eq:g2zero}
\end{equation}
$\eta_j$ is the detection efficiency without the fiber,
$d_j$ is the dark-count probability, 
and $T_j=10^{-\alpha L_j/10}$ is the transmission of
the fiber of length $L_j$ between the source and user $j\in\{A,B\}$, with
$\alpha=0.2$~dB/km.
In particular, photon loss along the transmission channels reduces the coincidence rate and increases the relative contribution of accidental coincidences, degrading the observed two-photon visibility.
For a Poissonian SPDC source ($\langle n\rangle\rightarrow\mu$,
$\langle n(n-1)\rangle\rightarrow\mu^2$, and
$\eta_{\mathrm{blink}}=1$), $\mu$ being the average number of SPDC photon pairs, Eq.~\eqref{eq:visibility} gives the visibility ~\cite{Kim2022}. 
Figure~\ref{fig:visibility}(a) shows the visibility $V_{\rm QD}$ as a function of the transmission distance $L$ for the QD source at four temperatures. 
For comparison, we include a source based on spontaneous parametric down-conversion (SPDC), which is widely used in entanglement-based QKD experiments, with the parameters of Ref.~\cite{Kim2022}.
The multipair term in Eq.~\eqref{eq:visibility_qd} scales with the channel transmission in the same way as the true coincidences, so its relative weight does not depend on distance. 
For the QD source, this term is suppressed by $g^{(2)}(0)$ and is negligible, and $V_{\rm QD}$ at short distances is limited by the source visibility $V_0$. 
For the SPDC source, multipair emission lowers the visibility noticeably even at short distances. 
The dark-count terms, in contrast, decay more slowly than the
true coincidences or not at all. 
Their relative weight therefore grows with distance, and the visibility of all sources eventually drops rapidly.
The total QBER after transmission follows from the visibility observed by Alice and Bob through Eq.~\eqref{eq:qber}  and is shown in Fig.~\ref{fig:qkd}(b).
It mirrors the behaviour of the visibility. 
The QBER of the QD source therefore crosses the 11\% threshold at a shorter distance when the temperature is higher.
In the security analysis, errors arising from eavesdropping and experimental imperfections are conservatively treated as potential information leakage to Eve.
The information revealed during error correction, together with the bounds imposed by the observed error rate, limits the extractable secret key.
Privacy amplification is subsequently applied to reduce Eve's information, typically using a randomly selected universal hash function to compress the sifted key into a shorter secure key. 
The performance of the protocol is quantified by the secret key rate, which is given by~\cite{Kim2022,Ma2007}

\begin{equation}
R_s \geq qQ_\lambda\left[1-f(\delta_b)H(\delta_b)-H(\delta_p)\right],
\label{eq:secure_key_rate}
\end{equation}
where \(q\) is the basis-reconciliation factor (\(q=1/2\) for the BBM92 protocol), \(Q_\lambda\) is the overall gain, corresponding to the probability of a joint detection per pump pulse. Here, \(\delta_b\) and \(\delta_p\) are the bit- and phase-error rates, respectively, \(f(\delta_b)\) characterizes the efficiency of error correction, and \(H(x)=-x\log_2x-(1-x)\log_2(1-x)\) is the binary entropy function. This bound assumes coherent attacks and applies in the asymptotic limit of an infinitely long key~\cite{Ma2007}. For symmetric measurement bases, we take \(\delta_b=\delta_p=E\), where \(E=(1-V_{\mathrm{QD}})/2\) is the QBER expressed in terms of the two-photon interference visibility \(V_{\mathrm{QD}}\). The secure key rate is then evaluated from the simulated visibility and sifted-key rate, assuming ideal error-correction efficiency, \(f(\delta_b)=1\) (the Shannon limit).
Figure~\ref{fig:qkd} shows the secure key rate, i.e., $R_s$ in
Eq.~\eqref{eq:secure_key_rate} multiplied by the pulse repetition rate, as a function
of the distance $L$. 
Each curve has two regimes.
The key rate of the QD source decreases with temperature at all distances. At
$L=0$, it falls from 17.4~bits/s at 2~K to 6.9~bits/s at 8~K, mainly because
phonon-induced dephasing increases the QBER.
The key rate is set by a trade-off between the number of photon pairs emitted
per pulse and the QBER. A larger pair probability increases the gain
$Q_\lambda$, but it also increases $E$ and therefore reduces the factor
$1-2H(E)$. For the SPDC source, additional errors come from multipair
emission.


\section{Conclusion}
\label{sec:conclusion}
We have presented theoretical study of time-bin
entangled photon pairs generated from the biexciton-exciton cascade of a
self-assembled quantum dot, and of their performance in the BBM92 quantum key
distribution protocol. 
We have demonstrated how exciton-phonon coupling degrades time-bin entanglement and secure key rates by developing a master equation based on the polaron transformation under the Born-Markov approximation.
The master equation clarifies the role of exciton-phonon coupling in terms of the analytical phonon-induced dephasing and decay rates.
As the bath temperature increases, the coherence between the early-early and late-late components decreases, while the undesired cross-time-bin populations increase, thereby degrading concurrence. This degradation directly affects the key distribution performance, leading to a higher quantum bit error rate, restricting the maximum secure transmission distance, and reducing the secure key rate.
The present analysis is based on the Born–Markov approximation and assumes the asymptotic limit of an infinitely long key. 
The framework presented here establishes a link between microscopic exciton–phonon interactions and QKD performance, providing a basis for the design and optimisation of quantum-dot sources for fibre-based quantum communication.

\begin{acknowledgments}
U.D. gratefully acknowledges a research fellowship from MoE, Government of India. P.K. acknowledges the grants (SRG/2023/000560) from ANRF (SERB) and NQM, DST, Government of India.
\end{acknowledgments}




\appendix

\section{Analytical form of the polaron master equation}
\label{app:polaron}

Here we give the explicit form of the phonon dissipator in
Eq.~\eqref{eq:Lph_main}. 
In the polaron frame, the system Hamiltonian is $H'_S(t)=\tilde{\Delta}|X\rangle\langle X|+\langle B\rangle X_g(t)$, with $X_g$ and $X_u$ defined in Sec. \ref{sec:polaron}.
\begin{equation}
X_m(t,\tau)=e^{-iH'_S(t)\tau/\hbar}\,X_m(t)\,e^{iH'_S(t)\tau/\hbar},
\qquad m=g,u.
\label{eq:Xmtau}
\end{equation}
The phonon Green functions are
\begin{align}
G_g(\tau)&=\langle B\rangle^2\big[\cosh\varphi(\tau)-1\big],\notag\\
G_u(\tau)&=\langle B\rangle^2\sinh\varphi(\tau),
\label{eq:Ggu}
\end{align}
where $\varphi(\tau)$ is the phonon propagator.
The nested commutators of $H'_S$ with $X_g$ and $X_u$ close on a finite set of operators and can be summed to
all orders in $\tau$,
\begin{align}
  X_g(t,\tau)&=f_g X_g+g_g U-h_g N, \notag\\
  X_u(t,\tau)&=f_u X_u-g_u Y-h_u Z-k_u\,(iW),
  \label{eq:Xtau}
\end{align}
with the Hermitian operators
\begin{align}
  Y &= |g\rangle\langle X|+|X\rangle\langle g|
      -|X\rangle\langle B|-|B\rangle\langle X|, \notag\\
  Z &= |g\rangle\langle g|-|B\rangle\langle B|, \notag\\
  U &= i\big(|g\rangle\langle X|-|X\rangle\langle g|
      +|B\rangle\langle X|-|X\rangle\langle B|\big), \notag\\
  iW &= i\big(|g\rangle\langle B|-|B\rangle\langle g|\big), \notag\\
  N &= \tfrac12\big(|g\rangle+|B\rangle\big)
      \big(\langle g|+\langle B|\big)-|X\rangle\langle X|,
  \label{eq:ops}
\end{align}
and the coefficients
\begin{align}
f_g(t,\tau)&=\frac{\tilde{\Delta}^2\cos(R\tau/\hbar)+8\lambda_B^2}{R^2}, \notag\\
g_g(t,\tau)&=\frac{\lambda\tilde{\Delta}}{R}\sin\Big(\frac{R\tau}{\hbar}\Big), \notag\\
h_g(t,\tau)&=\frac{4\lambda\lambda_B\tilde{\Delta}}{R^2}\Big[1-\cos\Big(\frac{R\tau}{\hbar}\Big)\Big], \notag\\
f_u(t,\tau)&=\Big[\cos\Big(\frac{\tilde{\Delta}\tau}{2\hbar}\Big)\cos\Big(\frac{R\tau}{2\hbar}\Big)\notag\\
&\quad -\frac{\tilde{\Delta}}{R}\sin\Big(\frac{\tilde{\Delta}\tau}{2\hbar}\Big)\sin\Big(\frac{R\tau}{2\hbar}\Big)\Big], \notag\\
g_u(t,\tau)&=\lambda\Big[\sin\Big(\frac{\tilde{\Delta}\tau}{2\hbar}\Big)\cos\Big(\frac{R\tau}{2\hbar}\Big)\notag\\
&\quad +\frac{\tilde{\Delta}}{R}\cos\Big(\frac{\tilde{\Delta}\tau}{2\hbar}\Big)\sin\Big(\frac{R\tau}{2\hbar}\Big)\Big], \notag\\
h_u(t,\tau)&=\frac{4\lambda\lambda_B}{R}\cos\Big(\frac{\tilde{\Delta}\tau}{2\hbar}\Big)\sin\Big(\frac{R\tau}{2\hbar}\Big), \notag\\
k_u(t,\tau)&=\frac{4\lambda\lambda_B}{R}\sin\Big(\frac{\tilde{\Delta}\tau}{2\hbar}\Big)\sin\Big(\frac{R\tau}{2\hbar}\Big).
\label{eq:coeffs}
\end{align}
Here $\lambda=\hbar\Omega(t)/2$, $\lambda_B=\langle B\rangle\lambda$,
$R=\sqrt{\tilde{\Delta}^2+8\lambda_B^2}$, and $\tilde{\Delta}=\hbar\Delta$ is the exciton detuning in units of energy.
The dissipator becomes
\begin{multline}
\mathcal L_{\rm ph}(t)\rho=-\frac{1}{\hbar^2}\int_0^\infty d\tau\Big\{G_g(\tau)\big[X_g,(f_gX_g+g_gU-h_gN)\rho\big]\\
+G_u(\tau)\big[X_u,(f_uX_u-g_uY-h_uZ-k_u\,iW)\rho\big]+\text{H.c.}\Big\}.
\label{eq:Lphint}
\end{multline}
Separating the real parts $\Gamma_j$ and imaginary parts $S_j$ of the integrals gives
\begin{align}
  \mathcal L_{\rm ph}(t)\rho={}&\Gamma_1\mathcal L(X_g)\rho-\Gamma_2\mathcal D(X_g,U)\rho+\Gamma_3\mathcal D(X_g,N)\rho \notag\\
  &+\Gamma_4\mathcal L(X_u)\rho+\Gamma_5\mathcal D(X_u,Y)\rho+\Gamma_6\mathcal D(X_u,Z)\rho \notag\\
  &+\Gamma_7\mathcal D(X_u,iW)\rho
  -iS_1\big[X_g^2,\rho\big]-iS_2\mathcal K(X_g,U)\rho \notag\\
  &+iS_3\mathcal K(X_g,N)\rho
  -iS_4\big[X_u^2,\rho\big]+iS_5\mathcal K(X_u,Y)\rho\notag \\
  &+iS_6\mathcal K(X_u,Z)\rho+iS_7\mathcal K(X_u,iW)\rho ,
  \label{eq:Lph}
\end{align}
where
\begin{align}
\mathcal L(A)\rho&=2A\rho A^\dagger-A^\dagger A\rho-\rho A^\dagger A,\notag\\
\mathcal D(A,O)\rho&=AO\rho+\rho OA-O\rho A-A\rho O,\notag\\
\mathcal K(A,O)\rho&=AO\rho-\rho OA+A\rho O-O\rho A.
\label{eq:superops}
\end{align}
The $\Gamma_1$ and $\Gamma_4$ terms have Lindblad form, and the other
$\Gamma_j$ multiply cross terms. The coefficients are
\begin{align}
\Gamma_1&=\frac{1}{\hbar^2}\int_0^\infty\! d\tau\,\operatorname{Re}\Big\{\langle B\rangle^2\big[\cosh\varphi(\tau)-1\big]\notag\\
&\quad\times \frac{\tilde{\Delta}^2\cos(R\tau/\hbar)+8\lambda_B^2}{R^2}\Big\},\\
\Gamma_2&=\frac{1}{\hbar^2}\int_0^\infty\! d\tau\,\operatorname{Re}\Big\{\langle B\rangle^2\big[\cosh\varphi(\tau)-1\big]\notag\\
&\quad\times \frac{\lambda\tilde{\Delta}}{R}\sin\Big(\frac{R\tau}{\hbar}\Big)\Big\},\\
\Gamma_3&=\frac{1}{\hbar^2}\int_0^\infty\! d\tau\,\operatorname{Re}\Big\{\langle B\rangle^2\big[\cosh\varphi(\tau)-1\big]\notag\\
&\quad\times \frac{4\lambda\lambda_B\tilde{\Delta}}{R^2}\Big[1-\cos\Big(\frac{R\tau}{\hbar}\Big)\Big]\Big\},\\
\Gamma_4&=\frac{1}{\hbar^2}\int_0^\infty\! d\tau\,\operatorname{Re}\Big\{\langle B\rangle^2\sinh\varphi(\tau)\notag\\
&\quad\times \Big[\cos\Big(\frac{\tilde{\Delta}\tau}{2\hbar}\Big)\cos\Big(\frac{R\tau}{2\hbar}\Big)\notag\\
&\quad -\frac{\tilde{\Delta}}{R}\sin\Big(\frac{\tilde{\Delta}\tau}{2\hbar}\Big)\sin\Big(\frac{R\tau}{2\hbar}\Big)\Big]\Big\},\\
\Gamma_5&=\frac{1}{\hbar^2}\int_0^\infty\! d\tau\,\operatorname{Re}\Big\{\langle B\rangle^2\sinh\varphi(\tau)\notag\\
&\quad\times \lambda\Big[\sin\Big(\frac{\tilde{\Delta}\tau}{2\hbar}\Big)\cos\Big(\frac{R\tau}{2\hbar}\Big)\notag\\
&\quad +\frac{\tilde{\Delta}}{R}\cos\Big(\frac{\tilde{\Delta}\tau}{2\hbar}\Big)\sin\Big(\frac{R\tau}{2\hbar}\Big)\Big]\Big\}
\end{align}
\begin{align}
\Gamma_6&=\frac{1}{\hbar^2}\int_0^\infty\! d\tau\,\operatorname{Re}\Big\{\langle B\rangle^2\sinh\varphi(\tau)\notag\\
&\quad\times \frac{4\lambda\lambda_B}{R}\cos\Big(\frac{\tilde{\Delta}\tau}{2\hbar}\Big)\sin\Big(\frac{R\tau}{2\hbar}\Big)\Big\},\\
\Gamma_7&=\frac{1}{\hbar^2}\int_0^\infty\! d\tau\,\operatorname{Re}\Big\{\langle B\rangle^2\sinh\varphi(\tau)\notag\\
&\quad\times \frac{4\lambda\lambda_B}{R}\sin\Big(\frac{\tilde{\Delta}\tau}{2\hbar}\Big)\sin\Big(\frac{R\tau}{2\hbar}\Big)\Big\}.
\label{eq:Gammas}
\end{align}
and
\begin{align}
S_1&=\frac{1}{\hbar^2}\int_0^\infty\! d\tau\,\operatorname{Im}\Big\{\langle B\rangle^2\big[\cosh\varphi(\tau)-1\big]\notag\\
&\quad\times \frac{\tilde{\Delta}^2\cos(R\tau/\hbar)+8\lambda_B^2}{R^2}\Big\},\\
S_2&=\frac{1}{\hbar^2}\int_0^\infty\! d\tau\,\operatorname{Im}\Big\{\langle B\rangle^2\big[\cosh\varphi(\tau)-1\big]\notag\\
&\quad\times \frac{\lambda\tilde{\Delta}}{R}\sin\Big(\frac{R\tau}{\hbar}\Big)\Big\},\\
S_3&=\frac{1}{\hbar^2}\int_0^\infty\! d\tau\,\operatorname{Im}\Big\{\langle B\rangle^2\big[\cosh\varphi(\tau)-1\big]\notag\\
&\quad\times \frac{4\lambda\lambda_B\tilde{\Delta}}{R^2}\Big[1-\cos\Big(\frac{R\tau}{\hbar}\Big)\Big]\Big\},\\
S_4&=\frac{1}{\hbar^2}\int_0^\infty\! d\tau\,\operatorname{Im}\Big\{\langle B\rangle^2\sinh\varphi(\tau)\notag\\
&\quad\times \Big[\cos\Big(\frac{\tilde{\Delta}\tau}{2\hbar}\Big)\cos\Big(\frac{R\tau}{2\hbar}\Big)\notag\\
&\quad -\frac{\tilde{\Delta}}{R}\sin\Big(\frac{\tilde{\Delta}\tau}{2\hbar}\Big)\sin\Big(\frac{R\tau}{2\hbar}\Big)\Big]\Big\},\\
S_5&=\frac{1}{\hbar^2}\int_0^\infty\! d\tau\,\operatorname{Im}\Big\{\langle B\rangle^2\sinh\varphi(\tau)\notag\\
&\quad\times \lambda\Big[\sin\Big(\frac{\tilde{\Delta}\tau}{2\hbar}\Big)\cos\Big(\frac{R\tau}{2\hbar}\Big)\notag\\
&\quad +\frac{\tilde{\Delta}}{R}\cos\Big(\frac{\tilde{\Delta}\tau}{2\hbar}\Big)\sin\Big(\frac{R\tau}{2\hbar}\Big)\Big]\Big\},\\
S_6&=\frac{1}{\hbar^2}\int_0^\infty\! d\tau\,\operatorname{Im}\Big\{\langle B\rangle^2\sinh\varphi(\tau)\notag\\
&\quad\times \frac{4\lambda\lambda_B}{R}\cos\Big(\frac{\tilde{\Delta}\tau}{2\hbar}\Big)\sin\Big(\frac{R\tau}{2\hbar}\Big)\Big\},\\
S_7&=\frac{1}{\hbar^2}\int_0^\infty\! d\tau\,\operatorname{Im}\Big\{\langle B\rangle^2\sinh\varphi(\tau)\notag\\
&\quad\times \frac{4\lambda\lambda_B}{R}\sin\Big(\frac{\tilde{\Delta}\tau}{2\hbar}\Big)\sin\Big(\frac{R\tau}{2\hbar}\Big)\Big\}.
\label{eq:shifts}
\end{align}

\section{Quantum State tomography}
\label{app:B}
We calculate the coincidence counts $n_\nu$ following Ref.~\cite{Aumann2022}.
To simulate the tomography, we assign a field operator to each detection window and express the coincidence counts through correlation functions of the QD.
The fields at the output of the analyzing interferometers are related to the
QD dipole operators $\sigma_B=\ket{X}\bra{B}$ and $\sigma_X=\ket{g}\bra{X}$. For the B and X photons, $j\in\{B,X\}$, the projections onto $\ket{E}$, $\ket{L}$, $\ket{+}$ and
$\ket{R}$ correspond to
\begin{equation}
\begin{aligned}
  E^{(+)}_{j,E}(t)&\propto\sigma_j(t),\\
  E^{(+)}_{j,L}(t)&\propto\sigma_j(t+t_d),\\
  E^{(+)}_{j,+}(t)&\propto\tfrac{1}{\sqrt2}
  \big[\sigma_j(t)+\sigma_j(t+t_d)\big],\\
  E^{(+)}_{j,R}(t)&\propto\tfrac{1}{\sqrt2}
  \big[\sigma_j(t)+i\,\sigma_j(t+t_d)\big].
\end{aligned}
\label{eq:fields}
\end{equation}

For the measurement state $\ket{\psi_\nu}$, the joint detection probability is
\begin{equation}
p^{(i,j)}_\nu(t)\propto\big\langle E^{(-)}_{i,\nu}(t)E^{(-)}_{j,\nu}(t)
E^{(+)}_{j,\nu}(t)E^{(+)}_{i,\nu}(t)\big\rangle,
\label{eq:pnu}
\end{equation}
where $E^{(-)}=[E^{(+)}]^\dagger$. Integrating over the detection window $T_w$ yields the coincidence count for measurement setting $\nu$,
\begin{equation}
 n_\nu\propto\int_0^{T_w}\!dt\,\Big[p^{(B,X)}_\nu(t)
+p^{(X,B)}_\nu(t)\Big].
  \label{eq:nnu}
\end{equation}
Here, $n_\nu$ follows from the joint detection probability of the B and X photons, evaluated at equal times within the time bins and integrated over the detection window $T_w$. 
For $t_d$ much longer than the radiative lifetimes, they contain only products of elements of
$\rho(t)$, which are listed for all 16 projections in Table~S1 of Ref.~\cite{Aumann2022}.

Having obtained the counts $n_\nu$ for the 16 projections from the numerical
simulation, we reconstruct $\rho^{\rm TP}$ with the relation used in
experiments~\cite{james2001}, Eq.~\eqref{Eq:rho_TP}. The transformation
matrices are
\begin{equation}
M_\nu=\sum_{i=1}^{16}\left(B^{-1}\right)_{i,\nu}\Lambda_i,
\label{eq:Mnu}
\end{equation}
where $\{\Lambda_i\}$ is a set of 16 linearly independent $4\times4$ matrices
that satisfy ${\rm Tr}(\Lambda_i\Lambda_j)=\delta_{ij}$. We choose
$\Lambda_i=\tfrac12\,\sigma_m\otimes\sigma_n$ with $m,n=0,1,2,3$, where
$\sigma_0$ is the identity and $\sigma_{1,2,3}$ are the Pauli matrices. The
elements of $B$ are determined by the projection states,
\begin{equation}
B_{\nu,i}=\bra{\phi_{1\nu}}\bra{\phi_{2\nu}}\,\Lambda_i\,
\ket{\phi_{1\nu}}\ket{\phi_{2\nu}}.
\label{eq:Bnu}
\end{equation}
In experiments, the recorded counts may differ from the estimated counts due to experimental inaccuracies and statistical fluctuations of coincidence counts, which have not been considered here.

\end{document}